\documentclass[aps,PRB,twocolumn,superscriptaddress,preprintnumbers]{revtex4-2}
\usepackage{amsmath,amssymb}
\usepackage{booktabs}
\usepackage{graphicx}

\begin{document}

\title{Cascaded Quantum Battery Based on Chiral Collective Dissipation}
\author{Motohiko Ezawa}
\affiliation{Department of Applied Physics, The University of Tokyo, 7-3-1 Hongo, Tokyo
113-8656, Japan}

\begin{abstract}
We study a quantum battery made of a one-dimensional chain of $L$ qubits
with chiral collective dissipation, where neighboring qubits dissipate
collectively with a relative phase $\phi $. The first qubit serves as a
quantum charger to be excited by a weak external drive, while the other $L-1$
qubits are used as a quantum battery. The phase $\phi $ controls the
direction and the strength of the nonreciprocity. When the strength of the
collective dissipation is tuned to match the exchange interaction between
the qubits at $\phi =-\pi /2$, the system becomes perfectly nonreciprocal,
and a cascaded quantum battery is realized, where there is no backflow from
the quantum battery to the quantum charger. In the absence of individual
dissipation, the ergotropy of all qubits is independent of the number of
qubits. The sum of their ergotropies increases with $L$ as $[1+(L-2)/4]W_{L}$%
, where $W_{L}$ is the ergotropy of the $L$th qubit.
\end{abstract}

\maketitle



\textbf{Introduction:} A quantum battery\cite%
{Alic,Ferra,CampRMP,Wang2026Rev,FerraRev}, which stores energy in quantum
systems such as qubits, is one of the promising applications of quantum
technologies. It will be useful for quantum computation\cite%
{Kurman2026,Caste} and the quantum internet. The ergotropy\cite{Alla,Franc}
measures the extractable energy stored in a quantum battery. A quantum
battery must be isolated from the environment in order to prevent
decoherence and noise. On the other hand, a quantum charger must be coupled
to an external field in order to supply energy. To reconcile these
requirements, the quantum battery and the quantum charger are separated\cite%
{Andolina2018}. One of the problems is the backflow of energy from the
quantum battery to the quantum charger due to reflection. One way to reduce
the reflection is to use nonreciprocity\cite%
{Ahmadi2024,Zhao2025,Guo2025,Lin2026,Khan2026,Khan2026X,Zafar2026,Zhang2026,Wang2026,Zheng2026,Fang}%
, where the energy flows from the quantum charger to the quantum battery. In
previous studies\cite%
{Ahmadi2024,Zhao2025,Guo2025,Lin2026,Khan2026,Khan2026X,Zafar2026,Zhang2026,Wang2026,Zheng2026,Fang}%
, nonreciprocity was introduced into quantum batteries made of bosonic
systems.

An open quantum system is described by the
Gorini--Kossakowski--Sudarshan--Lindblad (GKSL) master equation.
Nonreciprocal models are derived from the GKSL equation by introducing
chiral collective dissipation. An interesting case is the unidirectional
condition, where perfect nonreciprocity is realized. Such a system is called
a cascaded quantum system\cite{Gardiner1993,Carmichael1993,Metelmann2015}.
It is useful for quantum batteries as well as for quantum communication.

In this paper, we study a nonreciprocal quantum battery made purely of
qubits coupled by the exchange interaction $J$ as illustrated in Fig.(\ref%
{FigIllust}). We consider a one-dimensional system of $L$ qubits with chiral
collective dissipation of strength $\gamma _{\text{col}}$ and relative phase 
$\phi $. We use the first qubit, which is weakly excited by an
electromagnetic wave, as a quantum charger and the other qubits as a quantum
battery. By tuning the chiral collecitive dissipation, we can realize a
cascade quantum battery, where there is no backflow from the quantum battery
to the quantum charger. It is interesting that the ergotropy of the last
qubit is independent of the number of qubits under the perfect
nonreciprocity condition, $J=\gamma _{\text{col}}/2$ and $\phi =-\pi /2$, if
we neglect the individual dissipation.

\begin{figure}[t]
\centerline{\includegraphics[width=0.42\textwidth]{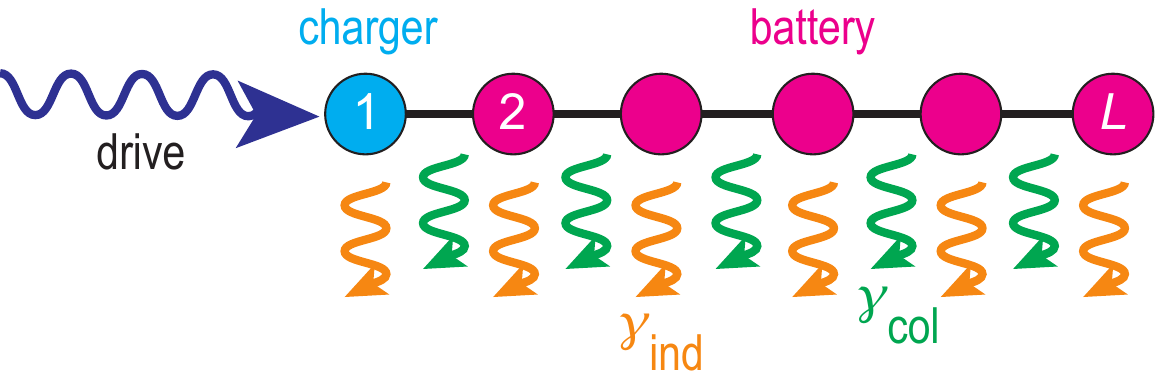}}
\caption{Illustration of a quantum charger and a quantum battery for $L=6$.
The first qubit is used as a quantum charger and the other qubits are used
as a quantum battery. There is collective (individual) dissipation indicated
by green (orange) wavy arrows.}
\label{FigIllust}
\end{figure}

\textbf{Model:} We consider a one-dimensional chain of $L$ coupled qubits
governed by the GKSL master equation\cite{Lindblad} 
\begin{equation}
\frac{d\rho }{dt}=\mathcal{L}\rho ={}-\frac{i}{\hbar }[H,\rho ]+\mathcal{D}%
\left( \rho \right)   \label{eqgksl}
\end{equation}%
with the dissipator%
\begin{equation}
\mathcal{D}\left( \rho \right) \equiv \sum_{\alpha =\text{col},\text{ind}%
}\sum_{j}\left( L_{j}^{\alpha }\rho L_{j}^{\alpha \dagger }-\frac{1}{2}%
\left\{ L_{j}^{\alpha \dagger }L_{j}^{\alpha },\rho \right\} \right) ,
\end{equation}%
where $\mathcal{L}$ is the Lindbladian, $\rho $ is the density matrix and $%
L_{j}^{\alpha }$ is the jump operator describing dissipation. The
Hamiltonian is 
\begin{equation}
H=H_{\omega }+H_{J}  \label{eqH}
\end{equation}%
with%
\begin{align}
H_{\omega }& \equiv \sum_{j=1}^{L}\frac{\hbar \omega }{2}\left( I_{j}-\sigma
_{j}^{z}\right) , \\
H_{J}& =-\hbar J\sum_{j=1}^{L-1}\left( \sigma _{j}^{+}\sigma
_{j+1}^{-}+\sigma _{j}^{-}\sigma _{j+1}^{+}\right) ,  \label{HJ}
\end{align}%
where $\hbar \omega $ is the energy splitting between the ground state and
the excited state\cite{Binder,Pintos} and $I_{j}$ is the unit matrix. $J$ is
the strength of the nearest-neighbor exchange interaction. We take $J>0$.

The collective dissipation operators are\cite{Begg,Choi2026} 
\begin{equation}
L_{j}^{\text{col}}=\sqrt{\gamma _{\text{col}}}\left( \sigma
_{j}^{+}+e^{-i\phi }\sigma _{j+1}^{+}\right) ,  \label{eqLminus}
\end{equation}%
where $j=1,\dots ,L-1$, $\gamma _{\text{col}}\geq 0$ is the strength of the
collective dissipation, and $\phi $ is the relative phase between the
neighboring qubits. The choice $\phi =-\pi /2$ gives $L_{j}^{\text{col}}=%
\sqrt{\gamma _{\text{col}}}(\sigma _{j}^{+}+i\sigma _{j+1}^{+})$. The
dissipation is chiral for $\phi =\pm \pi /2$. The individual dissipation
operator%
\begin{equation}
L_{j}^{\text{ind}}=\sqrt{\gamma _{\text{ind}}}\sigma _{j}^{+}  \label{eqLind}
\end{equation}%
with $j=1,\dots ,L$ and $\gamma _{\text{ind}}\geq 0$ describes the
dissipation of each qubit. We use the convention that the state $\lvert
0\rangle =(1,0)^{T}$ is the ground state with energy $0$ and $\sigma ^{z}=+1$%
, while the state $\lvert 1\rangle =(0,1)^{T}$ is the excited state with
energy $\hbar \omega $ and $\sigma ^{z}=-1$. With this convention, $\sigma
^{-}=\lvert 1\rangle \langle 0\rvert $ raises the energy, while $\sigma
^{+}=\lvert 0\rangle \langle 1\rvert $ lowers it, so that $L_{j}^{\text{col}%
} $ describes the collective dissipation.

We excite the first qubit by an electromagnetic wave with the frequency $%
\Omega $. Then, the Hamiltonian (\ref{eqgksl}) is given by%
\begin{equation}
H(t)=H_{\omega }+H_{J}+V_{\mathrm{drive}}(t)
\end{equation}%
with%
\begin{equation}
V_{\mathrm{drive}}(t)=\hbar \varepsilon \left( \sigma _{1}^{+}e^{i\Omega
t}+\sigma _{1}^{-}e^{-i\Omega t}\right) .
\end{equation}%
We move to the frame rotating at $\Omega $ via the unitary transformation $%
\mathcal{U}(t)=\exp (-iH_{\Omega }t/\hbar )$ with $H_{\Omega }\equiv
\sum_{j=1}^{L}\frac{\hbar \Omega }{2}\left( I_{j}-\sigma _{j}^{z}\right) $.
Because $\sigma ^{-}=\lvert 1\rangle \langle 0\rvert $ raises the qubit
energy in our convention, the phase factors take the form $e^{\pm i\Omega t}$%
. We obtain the time-independent Hamiltonian in this rotating frame,%
\begin{equation}
H_{\varepsilon }=\sum_{j=1}^{L}\frac{\hbar \left( \omega -\Omega \right) }{2}%
\left( I_{j}-\sigma _{j}^{z}\right) +H_{J}+\hbar \varepsilon \sigma _{1}^{x}
\label{eqHdrive}
\end{equation}%
The dissipators $\mathcal{D}\left( \rho \right) $\ are invariant under this
transformation. In the following, we consider the resonant case $\Omega
=\omega $.

We rewrite the master equation in the rotating frame as 
\begin{equation}
\frac{d\rho }{dt}=-\frac{i}{\hbar }\left( H_{\mathrm{eff}}\rho -\rho H_{%
\mathrm{eff}}^{\dagger }\right) +\sum_{j=1}^{L-1}\sum_{\alpha =\text{col},%
\text{ind}}L_{j}^{\alpha }\rho L_{j}^{\alpha \dagger },  \label{drdt}
\end{equation}%
where the last term is the quantum jump term, and%
\begin{align}
H_{\mathrm{eff}} &=\hbar \varepsilon \sigma _{1}^{x}-i\hbar
\sum_{j=1}^{L}\left( z_{j}\Gamma _{\text{col}}+\Gamma _{\text{ind}}\right) 
\hat{n}_{j}  \notag \\
&-\hbar \sum_{j=1}^{L-1}\left[ J_{\rightarrow }\sigma _{j}^{+}\sigma
_{j+1}^{-}+J_{\leftarrow }\sigma _{j}^{-}\sigma _{j+1}^{+}\right]
\label{Heff}
\end{align}%
is the effective non-Hermitian Hamiltonian. Here, $\hat{n}_{j}\equiv \sigma
_{j}^{-}\sigma _{j}^{+}=|1\rangle \langle 1|_{j}$ is the excited-state
projector of the $j$th qubit, and $z_{j}=2-\delta _{1,j}-\delta _{L,j}$
counts the number of dissipative bonds attached to site $j$, namely $%
z_{1}=z_{L}=1$ at the open boundaries and $z_{j}=2$ in the bulk ($2\leq
j\leq L-1$). We have also defined the forward and backward hopping amplitudes%
\begin{equation}
J_{\rightarrow }\equiv J+i\Gamma _{\text{col}}e^{i\phi },\qquad
J_{\leftarrow }\equiv J+i\Gamma _{\text{col}}e^{-i\phi }  \label{eqJRJL}
\end{equation}%
with%
\begin{equation}
\Gamma _{\text{col}}\equiv \frac{1}{2}\gamma _{\text{col}},\qquad \Gamma _{%
\text{ind}}\equiv \frac{1}{2}\gamma _{\text{ind}}.
\end{equation}%
This is a nonreciprocal spin-chain model\cite{Alca,Albert,Begg}. See the
derivation of Eq.(\ref{Heff}) in Appendix \ref{AppnonHerm}.

\textbf{Two-qubit system:} We first consider the driven two-qubit system in
the rotating frame. We derive the steady-state population of the excited
state of the second qubit (battery) in the weak-driving regime ($\varepsilon
\ll \gamma _{\text{col}},J$), and subsequently evaluate the corresponding
steady-state ergotropy $W_{2}(\infty )$.

The Hamiltonian of the two-qubit system is given by 
\begin{equation}
H_{\varepsilon }=-\hbar J(\sigma _{1}^{+}\sigma _{2}^{-}+\sigma
_{1}^{-}\sigma _{2}^{+})+\hbar \varepsilon \sigma _{1}^{x}.
\end{equation}%
In the weak-driving limit ($\varepsilon \rightarrow 0$), the system remains
predominantly in the ground state $|00\rangle $, and the amplitude of the
doubly excited state $|11\rangle $ is of the order of $\varepsilon ^{2}$.
Thus, up to the first order in $\varepsilon $, the steady state is
approximated by a pure state restricted to the zero- and single-excitation
subspaces, 
\begin{equation}
|\psi _{\mathrm{ss}}\rangle \propto |00\rangle +a_{1}|10\rangle
+a_{2}|01\rangle ,  \label{eqpsiss}
\end{equation}%
where the single-excitation amplitudes $a_{1},a_{2}$ are of the order of $%
\varepsilon $. The quantum jump term in Eq.(\ref{drdt}) does not contribute
to the equations of motion in the single-excitation subspaces, and identical
to the non-Hermitian Schr\"{o}dinger equation%
\begin{equation}
i\hbar \frac{d}{dt}%
\begin{pmatrix}
a_{1} \\ 
a_{2}%
\end{pmatrix}%
=H_{\mathrm{eff}}^{\left( 1\right) }%
\begin{pmatrix}
a_{1} \\ 
a_{2}%
\end{pmatrix}%
+%
\begin{pmatrix}
\hbar \varepsilon \\ 
0%
\end{pmatrix}%
,  \label{dadt}
\end{equation}%
by treating the coherent drive $\hbar \varepsilon \sigma _{1}^{-}$ as a weak
source term from $|00\rangle $. Here, $H_{\mathrm{eff}}^{\left( 1\right) }$
is the non-Hermitian Hamiltonian (\ref{Heff}) projected onto the
single-excitation subspace $\{|10\rangle ,|01\rangle \}$. We note that the
quantum jump term does not contribute to the non-Hermitian Schr\"{o}dinger
equation without postselection. See Appendix~\ref{AppnonHerm} for derivation
of Eq.(\ref{dadt}) and more about the justification to neglect the quantum
jump term.

We define the population of the excited state $P_{j}=\langle 1\rvert \rho
_{j}\lvert 1\rangle $ and the coherence $c_{j}=\langle 0\rvert \rho
_{j}\lvert 1\rangle $, where $\rho _{j}\equiv $Tr$_{j}\rho $ is the reduced
density matrix of the $j$th qubit, and Tr$_{j}$ represents the trace over
qubits other than $j$. In the steady state, they are expressed in terms of
the amplitudes as 
\begin{align}
P_{j}& \equiv \langle 1|\rho _{j}|1\rangle \simeq |a_{j}|^{2},  \label{Pj} \\
c_{j}& \equiv \langle 0|\rho _{j}|1\rangle \simeq a_{j}^{\ast }\quad (j=1,2).
\label{cj}
\end{align}%
See Appendix \ref{AppPjcj} for the derivation. The effective non-Hermitian
Hamiltonian is explicitly given by%
\begin{equation}
H_{\mathrm{eff}}^{\left( 1\right) }=\hbar 
\begin{pmatrix}
-i\left( \Gamma _{\text{col}}+\Gamma _{\text{ind}}\right) & -J_{\leftarrow }
\\ 
-J_{\rightarrow } & -i\left( \Gamma _{\text{col}}+\Gamma _{\text{ind}}\right)%
\end{pmatrix}%
,
\end{equation}%
where%
\begin{align}
\left\vert J_{\rightarrow }\right\vert ^{2} &=J^{2}+\Gamma _{\text{col}%
}^{2}-2J\Gamma _{\text{col}}\sin \phi , \\
\left\vert J_{\leftarrow }\right\vert ^{2} &=J^{2}+\Gamma _{\text{col}%
}^{2}+2J\Gamma _{\text{col}}\sin \phi , \\
J_{\rightarrow }J_{\leftarrow } &=J^{2}-\Gamma _{\text{col}}^{2}+2iJ\Gamma _{%
\text{col}}\cos \phi .
\end{align}%
The hopping is nonreciprocal for $\sin \phi \neq 0$, $\left\vert
J_{\rightarrow }\right\vert \neq \left\vert J_{\leftarrow }\right\vert $,
while it is reciprocal for $\phi =0,\pi $. The backward hopping vanishes, $%
J_{\leftarrow }=0$, only when%
\begin{equation}
\Gamma _{\text{col}}=J\quad \text{and}\quad \phi =-\frac{\pi }{2},
\label{eqcascade}
\end{equation}%
which is the condition for perfect nonreciprocity from the charger to the
battery. On the other hand, the forward hopping vanishes, $J_{\rightarrow
}=0 $, for $\Gamma _{\text{col}}=J$ and $\phi =\pi /2$, where no energy is
transferred to the battery. At $\phi =-\pi /2$, we have $J_{\rightarrow
}=J+\Gamma _{\text{col}}$ and $J_{\leftarrow }=J-\Gamma _{\text{col}}$.

The stationary equation follows from Eq.~(\ref{dadt}), 
\begin{equation}
H_{\mathrm{eff}}^{\left( 1\right) }%
\begin{pmatrix}
a_{1} \\ 
a_{2}%
\end{pmatrix}%
=-%
\begin{pmatrix}
\hbar \varepsilon \\ 
0%
\end{pmatrix}%
,
\end{equation}%
which is solved for $a_{1}$ and $a_{2}$ as%
\begin{align}
a_{1}& =\frac{-i\varepsilon \left( \Gamma _{\text{col}}+\Gamma _{\text{ind}%
}\right) }{J^{2}+2\Gamma _{\text{col}}\Gamma _{\text{ind}}+\Gamma _{\text{ind%
}}^{2}+2iJ\Gamma _{\text{col}}\cos \phi }, \\
a_{2}& =\frac{\varepsilon \left( J+i\Gamma _{\text{col}}e^{i\phi }\right) }{%
J^{2}+2\Gamma _{\text{col}}\Gamma _{\text{ind}}+\Gamma _{\text{ind}%
}^{2}+2iJ\Gamma _{\text{col}}\cos \phi }.
\end{align}%
The steady-state battery population is 
\begin{align}
P_{2}& =|a_{2}|^{2}  \notag \\
& \simeq \frac{\varepsilon ^{2}\left( J^{2}+\Gamma _{\text{col}%
}^{2}-2J\Gamma _{\text{col}}\sin \phi \right) }{\left( J^{2}+2\Gamma _{\text{%
col}}\Gamma _{\text{ind}}+\Gamma _{\text{ind}}^{2}\right) ^{2}+4J^{2}\Gamma
_{\text{col}}^{2}\cos ^{2}\phi }.  \label{P2col}
\end{align}%
The ergotropy of the $j$th qubit is given by\cite%
{Alla,Franc,Xuan,EzawaBattery}%
\begin{equation}
W_{j}=\hbar \omega \left[ P_{j}-\frac{1}{2}+\frac{1}{2}\sqrt{%
(1-2P_{j})^{2}+4\lvert c_{j}\rvert ^{2}}\right] .  \label{eqWj}
\end{equation}%
See Appendix \ref{Appergo} for the derivation of Eq.~(\ref{eqWj}).

In the weak-driving limit ($\varepsilon \ll \gamma _{\text{col}},J$), we
have $P_{2}=|a_{2}|^{2}=\mathcal{O}(\varepsilon ^{2})$ and $|c_{2}|=|a_{2}|=%
\mathcal{O}(\varepsilon )$. Expanding the square root up to the order of $%
\varepsilon ^{2}$ in Eq.(\ref{eqWj}), we obtain 
\begin{equation}
W_{2}(\infty )\simeq \hbar \omega P_{2}.  \label{eqw2c}
\end{equation}

\begin{figure}[t]
\centerline{\includegraphics[width=0.48\textwidth]{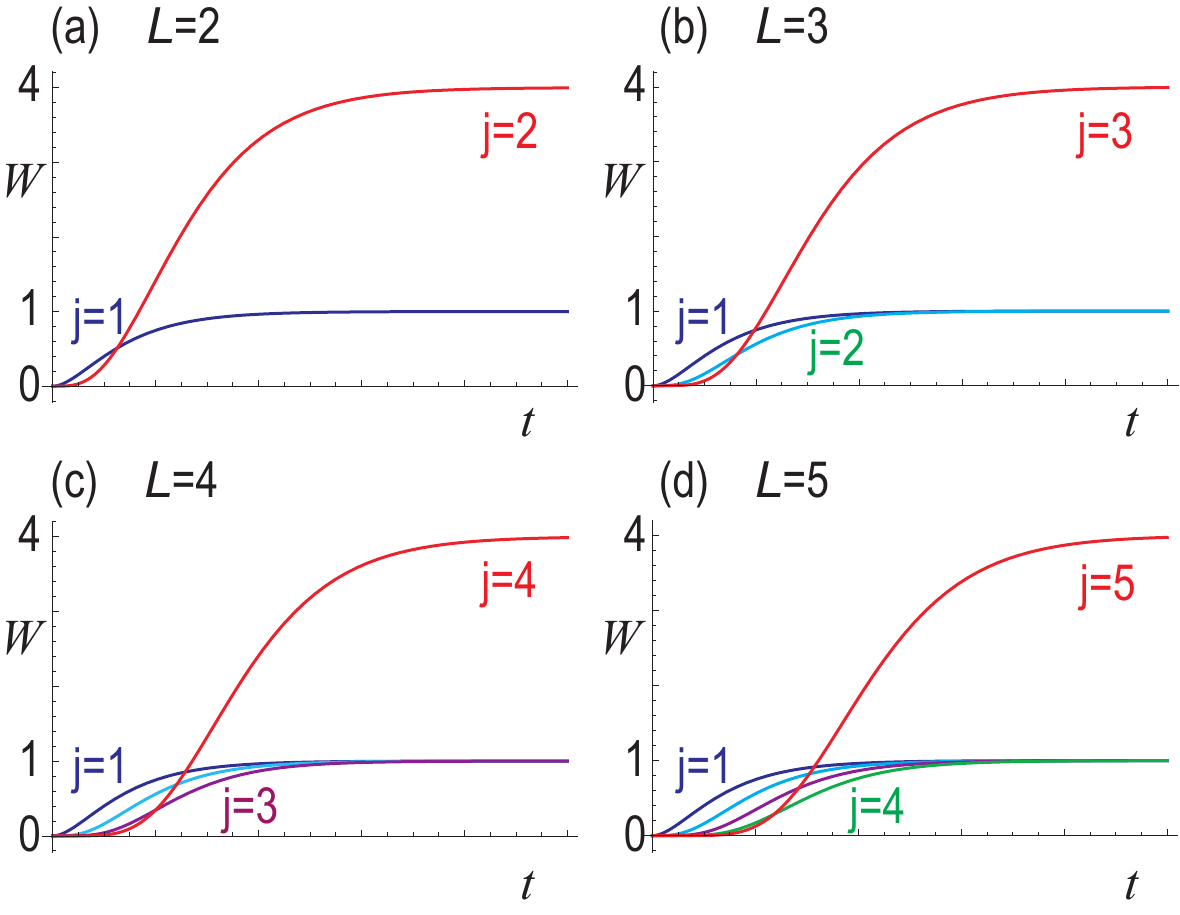}}
\caption{Dynamics of the ergotropy $W_{j}\left( t\right) $ for (a) $L=2$,
(b) $L=3$, (c) $L=4$, and (d) $L=5$. The stationary ergotropy $W_{L}\left(
\infty \right) $ of the last qubit is four times as large as those of the
other qubits. The vertical axis is the ergotropy $W_{j}\left( t\right) $ in
units of $J$. We have set $\protect\gamma _{\text{col}}=J$, $\protect\phi =-%
\protect\pi /2$ and $\protect\gamma _{\text{ind}}=0$. }
\label{FigDynamics}
\end{figure}

It follows from Eqs.(\ref{P2col}) and (\ref{eqw2c}) that 
\begin{equation}
W_{2}(\infty )=\frac{\hbar \omega \varepsilon ^{2}\left( J^{2}+\Gamma _{%
\text{col}}^{2}-2J\Gamma _{\text{col}}\sin \phi \right) }{\left(
J^{2}+2\Gamma _{\text{col}}\Gamma _{\text{ind}}+\Gamma _{\text{ind}%
}^{2}\right) ^{2}+4J^{2}\Gamma _{\text{col}}^{2}\cos ^{2}\phi }.
\label{eqW2phi}
\end{equation}%
The numerator is maximized and the denominator is minimized at $\phi =-\pi
/2 $ for fixed $J$, $\Gamma _{\text{col}}$ and $\Gamma _{\text{ind}}$.
Hence, the ergotropy is maximized at $\phi =-\pi /2$, where%
\begin{equation}
W_{2}(\infty )=\frac{\hbar \omega \varepsilon ^{2}(J+\Gamma _{\text{col}%
})^{2}}{\left( J^{2}+2\Gamma _{\text{col}}\Gamma _{\text{ind}}+\Gamma _{%
\text{ind}}^{2}\right) ^{2}}.
\end{equation}%
In particular, we find%
\begin{equation}
W_{2}(\infty )=\frac{\hbar \omega \varepsilon ^{2}\left( J^{2}+\Gamma _{%
\text{col}}^{2}-2J\Gamma _{\text{col}}\sin \phi \right) }{J^{2}\left(
J^{2}+4\Gamma _{\text{col}}^{2}\cos ^{2}\phi \right) }
\end{equation}%
for $\gamma _{\text{ind}}=0$ and 
\begin{equation}
W_{2}(\infty )=\frac{\hbar \omega \varepsilon ^{2}J^{2}}{\left( J^{2}+\Gamma
_{\text{ind}}^{2}\right) ^{2}}
\end{equation}%
for $\gamma _{\text{col}}=0$. For small $\Gamma _{\text{col}}$ and $\gamma _{%
\text{ind}}=0$, we have%
\begin{equation}
W_{2}(\infty )\simeq \frac{\hbar \omega \varepsilon ^{2}}{J^{2}}\left( 1-%
\frac{2\Gamma _{\text{col}}}{J}\sin \phi \right) .
\end{equation}%
Namely, weak collective dissipation increases the ergotropy for $\sin \phi
<0 $ and decreases it for $\sin \phi >0$, while the individual dissipation
decreases it at $\gamma _{\text{col}}=0$. At $\phi =-\pi /2$ and $\gamma _{%
\text{ind}}=0$, the ergotropy $W_{2}(\infty )=\hbar \omega \varepsilon
^{2}(J+\Gamma _{\text{col}})^{2}/J^{4}$ increases monotonically with
increasing collective dissipation. In the reciprocal case $\phi =0,\pi $
with $\gamma _{\text{ind}}=0$, the ergotropy $W_{2}(\infty )=\hbar \omega
\varepsilon ^{2}(J^{2}+\Gamma _{\text{col}}^{2})/[J^{2}(J^{2}+4\Gamma _{%
\text{col}}^{2})]$ decreases monotonically with increasing collective
dissipation.

\begin{figure}[t]
\centerline{\includegraphics[width=0.48\textwidth]{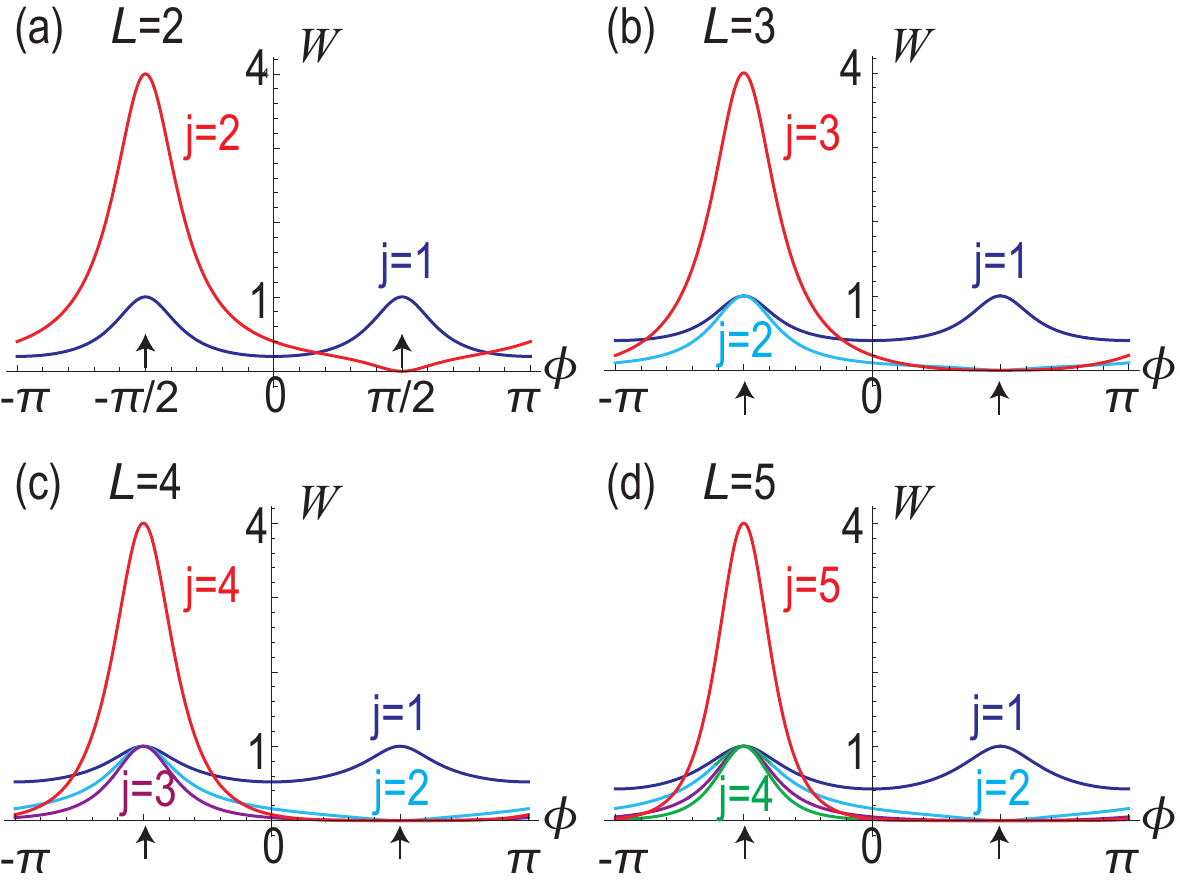}}
\caption{Stationary value of the ergotropy $W_{j}\left( \infty \right) $ as
a texttion of $\protect\phi $ in the range $-\protect\pi \leq \protect\phi %
\leq \protect\pi $ for (a) $L=2$, (b) $L=3$, (c) $L=4$, and (d) $L=5$. The
vertical axis is the ergotropy $W_{j}\left( \infty \right) $ in units of $J$%
. We have set $\protect\gamma _{\text{col}}=J$ and $\protect\gamma _{\text{%
ind}}=0$. }
\label{FigPhi}
\end{figure}

For the perfectly nonreciprocal case $\Gamma _{\text{col}}=J$ and $\phi
=-\pi /2$, it follows from Eq.(\ref{eqW2phi}) that 
\begin{equation}
W_{2}(\infty )=\frac{4\hbar \omega \varepsilon ^{2}J^{2}}{\left( J+\Gamma _{%
\text{ind}}\right) ^{4}},
\end{equation}%
and the dynamics starting from the ground state is given by%
\begin{equation}
W_{2}\left( t\right) =\frac{4\hbar \omega \varepsilon ^{2}J^{2}\left\vert
1-e^{-\left( J+\Gamma _{\text{ind}}\right) t}\left[ 1+\left( J+\Gamma _{%
\text{ind}}\right) t\right] \right\vert ^{2}}{\left( J+\Gamma _{\text{ind}%
}\right) ^{4}}.
\end{equation}%
The dynamics of the ergotropy is shown in Fig.\ref{FigDynamics}(a). The
ergotropy monotonically increases and takes a stationary value. We note that
the ergotropy continue to oscillate and does not reach a stationary value in
the absence of chiral collective dissipation $\gamma _{\text{col}}$. The
angle dependence of the stationary ergotropy $W_{2}(\infty )$ is shown in
Fig.\ref{FigPhi}(a). $W_{2}(\infty )$ takes the maximum value at $\phi =-\pi
/2$ and $W_{2}(\infty )=0$ at $\phi =\pi /2$, where there is unidirectional
flow from a quantum charger (battery) to a quantum battery (charger) for $%
\phi =-\pi /2$ ($\phi =\pi /2$). The ergotropy is symmetric only for the
quanum charager ($j=1$) and there is also a peak at $\phi =\pi /2$.

$L$\textbf{-qubit system:} We next study a chain of length $L$ also in the
weak-driving regime ($\varepsilon \ll \gamma _{\text{col}},J$). The steady
state is expanded in the zero- and single-excitation subspaces as%
\begin{equation}
|\psi _{\mathrm{ss}}\rangle \propto |0\rangle ^{\otimes
L}+\sum_{j=1}^{L}a_{j}\sigma _{j}^{-}|0\rangle ^{\otimes L}.
\end{equation}%
The equations of motion read 
\begin{equation}
i\dot{a}_{j}=\varepsilon \delta _{j,1}-i\left[ z_{j}\Gamma _{\text{col}%
}+\Gamma _{\text{ind}}\right] a_{j}-J_{\rightarrow }a_{j-1}-J_{\leftarrow
}a_{j+1},  \label{eqajt}
\end{equation}%
where $a_{j}(0)=0$ for the dynamics starting from the ground state, $%
a_{0}=a_{L+1}=0$, and $J_{\rightarrow }$ and $J_{\leftarrow }$ are given by
Eq.~(\ref{eqJRJL}). This is the Hatano--Nelson model\cite{Hatano} with
complex hopping amplitudes. See Appendix~\ref{AppnonHerm} for the derivation
of Eq.~(\ref{eqajt}). We note that each bulk qubit is subject to the
collective dissipation of two bonds, while the individual dissipation acts
once on every qubit.

When $\Gamma _{\text{col}}=J$ and $\phi =-\pi /2$, the system is perfectly
nonreciprocal with $J_{\rightarrow }=2J$ and $J_{\leftarrow }=0$, and the
stationary equation (\ref{eqajt}) is simplified as 
\begin{equation}
0=\varepsilon \delta _{j,1}-i\left[ z_{j}\Gamma _{\text{col}}+\Gamma _{\text{%
ind}}\right] a_{j}-2Ja_{j-1}.
\end{equation}%
It is solved sequentially as 
\begin{align}
a_{1} &=-\frac{i\varepsilon }{J+\Gamma _{\text{ind}}}, \\
a_{j} &=\left( \frac{2iJ}{2J+\Gamma _{\text{ind}}}\right) ^{j-1}a_{1}\quad 
\text{for }1\leq j\leq L-1, \\
a_{L} &=\frac{2iJ}{J+\Gamma _{\text{ind}}}\left( \frac{2iJ}{2J+\Gamma _{%
\text{ind}}}\right) ^{L-2}a_{1}
\end{align}%
for $L\geq 2$. Then, we find that the ergotropy is given by 
\begin{align}
W_{j} &=\frac{\hbar \omega \varepsilon ^{2}}{\left( J+\Gamma _{\text{ind}%
}\right) ^{2}}\left( \frac{2J}{2J+\Gamma _{\text{ind}}}\right) ^{2j-2},
\label{eqWjcas} \\
W_{L} &=\frac{4\hbar \omega \varepsilon ^{2}J^{2}}{\left( J+\Gamma _{\text{%
ind}}\right) ^{4}}\left( \frac{2J}{2J+\Gamma _{\text{ind}}}\right) ^{2L-4},
\label{eqWLcas}
\end{align}%
where Eq.~(\ref{eqWjcas}) is valid for $1\leq j\leq L-1$. The ergotropy $%
W_{L}$ decreases with increasing $L$ for $\gamma _{\text{ind}}>0$. In the
absence of the individual dissipation, $\gamma _{\text{ind}}=0$, the results
for the last qubit reduce to%
\begin{equation}
W_{j}=\hbar \omega \frac{\varepsilon ^{2}}{J^{2}}
\end{equation}%
for $1\leq j\leq L-1$ and%
\begin{equation}
W_{L}=\hbar \omega \frac{4\varepsilon ^{2}}{J^{2}},
\end{equation}%
where the ergotropy is independent of the length $L$. The reason that the
ergotropy of $W_{L}$\ is four time larger than the other is that the
dissipation from $\gamma _{\text{col}}$\ is half at the last qubit. Then,
the sum of their ergotropies increases with $L$ as $[1+(L-2)/4]W_{L}$.

The dynamics of the ergotropy is shown in Fig.\ref{FigDynamics}(b), (c) and
(d) for the case of $L=3,4,5$, respectively. The angle dependence of the
stationary ergotropy is shown in Fig.\ref{FigPhi}(b), (c) and (d). It has a
sharp peak at $\phi =-\pi /2$. The ergotropy is symmetric only for the
quanum charager ($j=1$) and there is also a peak at $\phi =\pi /2$. The
ergotropy is \ almost zero for $0<\phi <\pi $ because the energy flow is
backward.

\textbf{Discussion:} We have studied a cascaded quantum battery made of a
chain of qubits with chiral collective dissipation characterized by the
relative phase $\phi $. We have found that the collective dissipation
enhances the ergotropy at $\phi =-\pi /2$. The phase $\phi $ controls the
nonreciprocity, where the energy is transferred preferentially from the
charger to the battery for $\sin \phi <0$, the transfer is reciprocal for $%
\sin \phi =0$, and it is suppressed for $\sin \phi >0$. The cascaded quantum
battery is realized at $\phi =-\pi /2$ and $J=\gamma _{\text{col}}/2$, where
perfect nonreciprocity is realized. The ergotropy increases linearly with
increasing the number of qubits.

The collective dissipation (\ref{eqLminus}) will be experimentally realized
in superconducting qubits\cite{Kannan,Mi2024,Joshi,Wang2024}, Bose-Einstein
condensate\cite{Liang,Zhao2025N} and digital quantum computer simluations%
\cite{Catta,Shen,Seki}.

This work is supported by Grants-in-Aid for Scientific Research from MEXT
KAKENHI (Grant No. 23H00171).

\appendix

\section{Derivation of Non-Hermitian Schr\"{o}dinger Equation}

\label{AppnonHerm}

\subsection{Quantum jump term}

Under a weak coherent drive $\hbar \varepsilon \sigma _{1}^{x}$ with $%
\varepsilon \ll \gamma _{\text{col}},J$, the system remains predominantly in
the vacuum state, while the single-excitation amplitudes scale as $%
a_{1},a_{2}$, which are of the order of $\varepsilon $. The doubly excited
amplitude is of the order of $\varepsilon ^{2}$. In the master equation, the
quantum jump terms feed into the single-excitation subspace only via
dissipation from the doubly excited state. Because the doubly excited
population is of the order of $\varepsilon ^{4}$, the recycling contribution
from quantum jumps to the single-excitation sector is of the order of $%
\varepsilon ^{4}$, which is negligible compared to the coherent driving and
non-Hermitian evolution terms of the order of $\varepsilon $. Thus, to the
leading order in $\varepsilon $, the steady state is accurately described by
the inhomogeneous non-Hermitian Schr\"{o}dinger equation.

\subsection{Non-Hermitian Hamiltonian}

The GKSL master equation is written as Eq.(\ref{drdt}), or 
\begin{equation}
\frac{d\rho }{dt}=-\frac{i}{\hbar }\left( H_{\mathrm{eff}}\rho -\rho H_{%
\mathrm{eff}}^{\dagger }\right) +\sum_{j=1}^{L-1}\sum_{\alpha =\text{col},%
\text{ind}}L_{j}^{\alpha }\rho L_{j}^{\alpha \dagger },
\end{equation}%
where the last term is the quantum jump term. The no-jump evolution is
governed by the effective non-Hermitian Hamiltonian 
\begin{equation}
H_{\mathrm{eff}}=H_{J}+\hbar \varepsilon \sigma _{1}^{x}-\frac{i\hbar }{2}%
\sum_{j=1}^{L-1}L_{j}^{\text{col}\dagger }L_{j}^{\text{col}}-\frac{i\hbar }{2%
}\sum_{j=1}^{L}L_{j}^{\text{ind}\dagger }L_{j}^{\text{ind}},
\end{equation}%
where $H_{J}$ is given by Eq.~(\ref{HJ}) in the main text. Using the
convention $\sigma _{j}^{-}=|1\rangle \langle 0|_{j}$ (raising) and $\sigma
_{j}^{+}=|0\rangle \langle 1|_{j}$ (lowering), each dissipative product
expands as 
\begin{align}
L_{j}^{\text{col}\dagger }L_{j}^{\text{col}}& =\gamma _{\text{col}}(\sigma
_{j}^{-}+e^{i\phi }\sigma _{j+1}^{-})(\sigma _{j}^{+}+e^{-i\phi }\sigma
_{j+1}^{+})  \notag \\
& =\gamma _{\text{col}}\bigl(\hat{n}_{j}+\hat{n}_{j+1}  \notag \\
& \quad +e^{-i\phi }\sigma _{j}^{-}\sigma _{j+1}^{+}+e^{i\phi }\sigma
_{j}^{+}\sigma _{j+1}^{-}\bigr), \\
L_{j}^{\text{ind}\dagger }L_{j}^{\text{ind}}& =\gamma _{\text{ind}}\hat{n}%
_{j},
\end{align}%
where $\hat{n}_{j}\equiv \sigma _{j}^{-}\sigma _{j}^{+}=|1\rangle \langle
1|_{j}$ is the excited-state projector of the $j$th qubit.

Summing over all bonds $j=1,\dots ,L-1$ and using $\Gamma _{\text{col}%
}=\gamma _{\text{col}}/2$, the collective part becomes 
\begin{align}
&-\frac{i\hbar }{2}\sum_{j=1}^{L-1}L_{j}^{\text{col}\dagger }L_{j}^{\text{col%
}}=-i\hbar \Gamma _{\text{col}}\sum_{j=1}^{L}z_{j}\hat{n}_{j}  \notag \\
&\quad -i\hbar \Gamma _{\text{col}}\sum_{j=1}^{L-1}\left( e^{-i\phi }\sigma
_{j}^{-}\sigma _{j+1}^{+}+e^{i\phi }\sigma _{j}^{+}\sigma _{j+1}^{-}\right) ,
\end{align}%
where $z_{j}=2-\delta _{1,j}-\delta _{L,j}$ counts the number of dissipative
bonds attached to site $j$, namely $z_{1}=z_{L}=1$ at the open boundaries
and $z_{j}=2$ in the bulk ($2\leq j\leq L-1$). On the other hand, the
individual part is $-i\hbar \Gamma _{\text{ind}}\sum_{j=1}^{L}\hat{n}_{j}$
with $\Gamma _{\text{ind}}=\gamma _{\text{ind}}/2$, which is uniform over
the chain.

The effective non-Hermitian Hamiltonian in the rotating frame is given by 
\begin{align}
H_{\mathrm{eff}}& =\hbar \varepsilon \sigma _{1}^{x}-i\hbar
\sum_{j=1}^{L}\left( z_{j}\Gamma _{\text{col}}+\Gamma _{\text{ind}}\right) 
\hat{n}_{j}  \notag \\
& -\hbar \sum_{j=1}^{L-1}\left[ J_{\rightarrow }\sigma _{j}^{+}\sigma
_{j+1}^{-}+J_{\leftarrow }\sigma _{j}^{-}\sigma _{j+1}^{+}\right] ,
\end{align}%
or Eq.~(\ref{Heff}) in the main text.

\subsection{Non-Hermitian Schr\"{o}dinger equation}

In the single-excitation subspace spanned by the states $|j\rangle \equiv
\sigma _{j}^{-}|0\cdots 0\rangle $ ($j=1,\dots ,L$), we expand the
unnormalized state vector as 
\begin{equation}
|\psi (t)\rangle =\sum_{j=1}^{L}a_{j}(t)|j\rangle .
\end{equation}%
Substituting $|\psi (t)\rangle $ into the non-Hermitian Schr\"{o}dinger
equation 
\begin{equation}
i\hbar \frac{d}{dt}|\psi (t)\rangle =H_{\mathrm{eff}}|\psi (t)\rangle
\end{equation}%
and using the relations 
\begin{align}
\hat{n}_{j}|k\rangle & =\delta _{jk}|k\rangle , \\
\sigma _{j}^{+}\sigma _{j+1}^{-}|j\rangle & =|j+1\rangle , \\
\sigma _{j}^{-}\sigma _{j+1}^{+}|j+1\rangle & =|j\rangle ,
\end{align}%
we obtain the coupled equations for the amplitudes $a_{j}(t)$ 
\begin{equation}
i\dot{a}_{j}=\varepsilon \delta _{j,1}-i\left( z_{j}\Gamma _{\text{col}%
}+\Gamma _{\text{ind}}\right) a_{j}-J_{\rightarrow }a_{j-1}-J_{\leftarrow
}a_{j+1},  \label{eqadot}
\end{equation}%
with the open boundary conditions $a_{0}=a_{L+1}=0$. We obtain Eq.~(\ref%
{dadt}) and (\ref{eqajt}) in the main text. At $\phi =-\pi /2$ without the
drive, it reads 
\begin{align}
\dot{a}_{j}& =\varepsilon \delta _{j,1}-\left( z_{j}\Gamma _{\text{col}%
}+\Gamma _{\text{ind}}\right) a_{j}  \notag \\
& +i(J+\Gamma _{\text{col}})a_{j-1}+i(J-\Gamma _{\text{col}})a_{j+1}.
\end{align}

\section{Population and coherence}

\label{AppPjcj}

In the weak-driving limit ($\varepsilon \ll \gamma _{\text{col}},J$), the
steady state of the two-qubit system is approximated up to the first order
in $\varepsilon $ by the pure state in Eq.~(\ref{eqpsiss}), 
\begin{equation}
|\psi _{\mathrm{ss}}\rangle \propto |00\rangle +a_{1}|10\rangle
+a_{2}|01\rangle ,
\end{equation}
where $a_{1},a_{2}$ are of the order of $\varepsilon $ and doubly excited
components $|11\rangle $ of the order of $\varepsilon ^{2}$ are neglected.
Up to the order of $\varepsilon ^{2}$, the normalization factor $%
1+|a_{1}|^{2}+|a_{2}|^{2}$ can be set to unity, and the full steady-state
density matrix $\rho _{\mathrm{ss}}\simeq |\psi _{\mathrm{ss}}\rangle
\langle \psi _{\mathrm{ss}}|$ expands as 
\begin{align}
\rho _{\mathrm{ss}}& \propto |00\rangle \langle 00|+a_{1}^{\ast }|00\rangle
\langle 10|+a_{2}^{\ast }|00\rangle \langle 01|  \notag \\
& \quad +a_{1}|10\rangle \langle 00|+|a_{1}|^{2}|10\rangle \langle
10|+a_{1}a_{2}^{\ast }|10\rangle \langle 01|  \notag \\
& \quad +a_{2}|01\rangle \langle 00|+a_{2}a_{1}^{\ast }|01\rangle \langle
10|+|a_{2}|^{2}|01\rangle \langle 01|.
\end{align}

Taking the partial trace over the second qubit, 
\begin{equation}
\rho _{1}=\mathrm{Tr}_{2}[\rho _{\mathrm{ss}}]=\langle 0|_{2}\rho _{\mathrm{%
ss}}|0\rangle _{2}+\langle 1|_{2}\rho _{\mathrm{ss}}|1\rangle _{2},
\end{equation}%
we obtain the reduced density matrix of the first qubit as 
\begin{equation}
\rho _{1}\simeq (1+|a_{2}|^{2})|0\rangle \langle 0|+a_{1}^{\ast }|0\rangle
\langle 1|+a_{1}|1\rangle \langle 0|+|a_{1}|^{2}|1\rangle \langle 1|.
\end{equation}%
Similarly, tracing over the first qubit, 
\begin{equation}
\rho _{2}=\mathrm{Tr}_{1}[\rho _{\mathrm{ss}}]=\langle 0|_{1}\rho _{\mathrm{%
ss}}|0\rangle _{1}+\langle 1|_{1}\rho _{\mathrm{ss}}|1\rangle _{1},
\end{equation}%
we obtain the reduced density matrix of the second qubit, 
\begin{equation}
\rho _{2}\simeq (1+|a_{1}|^{2})|0\rangle \langle 0|+a_{2}^{\ast }|0\rangle
\langle 1|+a_{2}|1\rangle \langle 0|+|a_{2}|^{2}|1\rangle \langle 1|.
\end{equation}

Evaluating the matrix elements $P_{j}\equiv \langle 1|\rho _{j}|1\rangle $
and $c_{j}\equiv \langle 0|\rho _{j}|1\rangle $ for $j=1,2$ directly, we
obtain Eqs.~(\ref{Pj}) and (\ref{cj}) in the main text.

\section{Ergotropy}

\label{Appergo}

We start from the Pauli expansion of the reduced density matrix $\rho _{j}$
for the $j$th qubit, 
\begin{equation}
\rho _{j}=\frac{I+\sum_{\mu =x,y,z}\rho _{j}^{\mu }\sigma ^{\mu }}{2}.
\end{equation}%
We write $\rho _{j}$ explicitly in the computational basis $\{|0\rangle
=(1,0)^{T},|1\rangle =(0,1)^{T}\}$ using the Pauli matrices $\sigma ^{x}$, $%
\sigma ^{y}$, and $\sigma ^{z}$. The density matrix is written as 
\begin{equation}
\rho _{j}=\frac{1}{2}%
\begin{pmatrix}
1+\rho _{j}^{z} & \rho _{j}^{x}-i\rho _{j}^{y} \\ 
\rho _{j}^{x}+i\rho _{j}^{y} & 1-\rho _{j}^{z}%
\end{pmatrix}%
.
\end{equation}%
Comparing this matrix representation with the definitions of the
excited-state population $P_{j}=\langle 1|\rho _{j}|1\rangle $ and the
coherence $c_{j}=\langle 0|\rho _{j}|1\rangle $, we obtain 
\begin{equation}
P_{j}=\frac{1-\rho _{j}^{z}}{2},\text{ or }\rho _{j}^{z}=1-2P_{j},
\end{equation}%
and 
\begin{equation}
c_{j}=\frac{\rho _{j}^{x}-i\rho _{j}^{y}}{2},\text{ or }\rho _{j}^{x}-i\rho
_{j}^{y}=2c_{j}.
\end{equation}%
Since $\rho _{j}^{x}$ and $\rho _{j}^{y}$ are real scalars, taking the
squared modulus of the latter relation, we obtain 
\begin{equation}
(\rho _{j}^{x})^{2}+(\rho _{j}^{y})^{2}=|\rho _{j}^{x}-i\rho
_{j}^{y}|^{2}=4|c_{j}|^{2},
\end{equation}%
and%
\begin{equation}
r_{j}=\sqrt{\sum_{\mu =x,y,z}(\rho _{j}^{\mu })^{2}}=\sqrt{%
(1-2P_{j})^{2}+4|c_{j}|^{2}}.
\end{equation}%
Finally, inserting $\rho _{j}^{z}$ and $r_{j}$ into the ergotropy formula
for a qubit\cite{Alla,Franc,EzawaBattery}, $W_{j}=\frac{\hbar \omega }{2}%
(r_{j}-\rho _{j}^{z})$, we obtain 
\begin{equation}
W_{j}=\hbar \omega \left[ P_{j}-\frac{1}{2}+\frac{1}{2}\sqrt{%
(1-2P_{j})^{2}+4|c_{j}|^{2}}\right] .
\end{equation}%
This is Eq.~(\ref{eqWj}) in the main text.

\end{document}